\documentclass[aps,prb,reprint,superscriptaddress,amsmath,amssymb,floatfix]{revtex4-2}
\usepackage{graphicx,bm,amsthm}
\usepackage[colorlinks,allcolors=blue]{hyperref}
\newcommand{\dk}{\int_{-\pi}^{\pi}\!\frac{dk}{2\pi}}
\newcommand{\tm}{\vartheta}
\begin{document}
\title{Cubic metals: a blind spot of Kohn's criterion and the charge order that closes it}
\author{Karim Rezouali}
\affiliation{Laboratoire de Physique Th\'eorique, Facult\'e des Sciences Exactes, Universit\'e de Bejaia, 06000 Bejaia, Alg\'erie}

\author{Selcuk S\"{o}zeri}
\affiliation{Institute of Physics and Halle-Berlin-Regensburg Cluster of Excellence CCE, Martin-Luther-University Halle-Wittenberg, 06099 Halle (Saale), Germany}
\affiliation{Faculty of Physics and CENIDE, University of Duisburg-Essen, D-47053 Duisburg, Germany}
\author{Samir Lounis}
\affiliation{Institute of Physics and Halle-Berlin-Regensburg Cluster of Excellence CCE, Martin-Luther-University Halle-Wittenberg, 06099 Halle (Saale), Germany}
\date{\today}
\begin{abstract}
By Kohn's criterion, a conductor is a state whose energy curves with a vector potential. We show that this criterion has a blind spot. When every Fermi point of a lattice band is a horizontal inflection, the linear Drude weight vanishes while the third-order weight stays finite, and the current starts as the cube of the field. Such cubic metals exist in any dimension; in one dimension they sit at a Lifshitz point reached by tuning a single hopping ratio. They behave as a critical point of transport: temperature, baths and disorder restore a linear weight that grows as the two-thirds power of the smearing energy, and under a periodic drive the third-to-first harmonic ratio crosses over universally from $1/3$ to $1/9$. Interactions decide the fate of this point. Because the bare velocity vanishes, weak repulsion has no small parameter: the Luttinger parameter flows on the single length $\sqrt{t/V}$ and falls below $1/2$ for every repulsion we can reach, so umklapp scattering turns the cubic metal into a commensurate charge-density-wave insulator, while attraction gives an ordinary metal.
\end{abstract}
\maketitle

\emph{Introduction.---}Since Kohn, the Drude weight $D$ has been the sharpest way to tell a conductor from an insulator. It is the curvature of the ground-state energy with respect to a uniform vector potential: finite in an ideal conductor, zero in an insulator~\cite{Kohn,ShastrySutherland,SWZ}. In one dimension it has become the standard probe of ballistic transport~\cite{CZP,Bertini}. Watanabe and Oshikawa extended the Kohn formula to all orders, defining nonlinear Drude weights as higher derivatives of the energy~\cite{WO,WLO}, and these turned out to be subtle objects: they can diverge with system size~\cite{TTK,TK}, depend on the order of limits~\cite{TOW}, and obey a hyperscaling form near the Mott transition of the Hubbard chain~\cite{IK}. Nonlinear currents and harmonic generation in solids are now routinely measured~\cite{Ghimire11,Ghimire19,Schubert,Hafez}, with intraband motion in a nonparabolic band as the simplest mechanism~\cite{Mikhailov}. In all these settings, however, the nonlinear response is a correction on top of a linear one that is already there.

Here we ask what happens when it is not. We call a state with
\begin{equation}
D=0,\qquad K\neq0 \label{def}
\end{equation}
a \emph{cubic metal}, $K$ being the third-order Drude weight. It carries current, but only at third order in the field. For free fermions such a state is easy to build: every Fermi point must be a horizontal inflection of the band. In two dimensions related points are known as higher-order van Hove singularities and have been studied for their divergent density of states~\cite{Yuan,Shtyk,Chandrasekaran,Efremov}. In one dimension the inflection is a Lifshitz point at which two Fermi points become six; its thermodynamics has been worked out in extended XY spin chains~\cite{TJ,Kurdadze}, and its conformal structure as a $z=3$ critical point has been analyzed~\cite{AM}. What it does to transport has not.

Our message is that the cubic metal is a critical point of transport rather than a phase. Every perturbation that smears the Fermi points restores a linear weight, but always as the two-thirds power of the smearing energy, and the harmonics of a driven current carry a universal fingerprint. Interactions then decide what the point becomes: repulsion opens a charge gap, attraction gives back an ordinary metal. We set $\hbar=e=1$, lattice spacing $1$, spinless fermions; $D$ and $K$ are per site, $j=\partial\mathcal E/\partial a$ is the particle current, $a$ the Peierls phase, $t$ the hopping and $\tm$ the time.

\emph{The blind spot.---}For a uniform field $E=\dot a$ the energy density is $\mathcal E(a)=\dk f_k\,\varepsilon_{k+a}$, so for inversion-symmetric occupations $f_k$ and band $\varepsilon_k$
\begin{align}
D&=\dk f_k\,\partial_k^2\varepsilon_k,\quad K=\dk f_k\,\partial_k^4\varepsilon_k,\nonumber\\
j&=Da+\tfrac{K}{6}a^3+\dots \label{DK}
\end{align}
For clean translation-invariant systems these are the Drude weights of Refs.~\cite{WO,WLO} at fixed populations. In a thermal state with $T>0$, $D=\dk(-F')v_k^2>0$ for any band that is not flat, so a cubic metal is a $T=0$ or nonthermal property. At $T=0$, $D=\sum_i|v_{k_i}|/2\pi$ vanishes only if the velocity vanishes at every Fermi point. This happens at a horizontal inflection, $v\propto(k-k_i)^2$, where $K=\sum_i|\partial_k^3\varepsilon_{k_i}|/2\pi$ stays positive and the density of states diverges as $|\varepsilon-\varepsilon_F|^{-2/3}$.

Such a ground state exists in any dimension. Take a smooth periodic band $\phi_{\bm k}$ whose surface $\phi=\mu$ encloses pockets without wrapping around the Brillouin zone, and set
\begin{equation}
\varepsilon_{\bm k}=t(\phi_{\bm k}-\mu)^3,\qquad t>0 .\label{cubicphi}
\end{equation}
Gauss's theorem turns $D$ and $K$ into surface integrals over $\phi=\mu$, where all first and second derivatives of $(\phi-\mu)^3$ vanish. Hence $D_{ij}=0$ and, for every direction $\bm u$ (SM~\cite{SM}),
\begin{equation}
K(\bm u)=6t\oint_{\phi=\mu}\frac{dS}{(2\pi)^d}\frac{(\bm u\cdot\nabla\phi)^4}{|\nabla\phi|}>0 .\label{Kgen}
\end{equation}
In $d\ge2$ this requires the velocity to vanish on a whole surface, a fine-tuned condition. In one dimension it costs a single parameter.

\begin{figure}[t]
\includegraphics[width=\columnwidth]{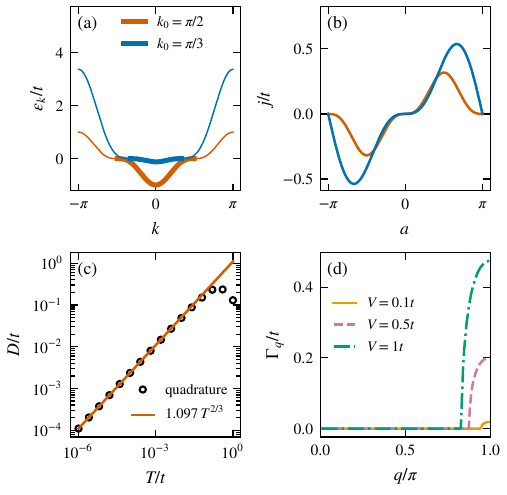}
\caption{The cubic metal at its Lifshitz point. (a)~Bands with filled states (thick) and (b)~current, Eq.~(\ref{jeq}). (c)~Linear weight $D(T)$ at half filling and the $T^{2/3}$ asymptote, Eq.~(\ref{DT}). (d)~Time-dependent Hartree--Fock growth rate at half filling ($V>0$, $N=1200$): the only instability lies near $q=2k_F=\pi$, toward a commensurate charge-density wave.\label{f1}}
\end{figure}

\emph{The chain at its Lifshitz point.---}For $\phi_k=-\cos k$ and $\mu=0$, Eq.~(\ref{cubicphi}) is the particle--hole symmetric chain $\varepsilon_k=-\tfrac{3t}{4}\cos k-\tfrac t4\cos3k$, with first- and third-neighbor hoppings $t_1=3t/8$ and $t_3=t/8$. Particle--hole symmetry pins the Fermi points at $\pm\pi/2$. For $t_3<t_1/3$ they are the only ones and $D=2(t_1-3t_3)/\pi$; for $t_3>t_1/3$ four more appear. The ratio $t_3/t_1=1/3$ is thus the Lifshitz point, and there the current is, exactly at all $a$,
\begin{equation}
j(a)=\frac t\pi\sin^3a,\qquad K=\frac{6t}{\pi}\label{jeq}
\end{equation}
[Fig.~\ref{f1}(b); the SM gives the result at any filling]. Temperature smears the Fermi points and brings the linear weight back,
\begin{equation}
D(T)\simeq\tfrac4\pi\Gamma(\tfrac23)\eta(\tfrac23)\,t^{1/3}T^{2/3}\approx1.10\,t^{1/3}T^{2/3},\label{DT}
\end{equation}
with $\eta$ the Dirichlet eta function [Fig.~\ref{f1}(c)]. The same $T^{2/3}$ law holds in every dimension. At fixed thermal populations and to leading order in $T$, the current is simply $j=D(T)a+Ka^3/6$, so the cubic term takes over above $a_c=\sqrt{6D/K}\simeq1.86\,(T/t)^{1/3}$, the phase at which the shift of the Fermi points equals their thermal width. A cubic metal can also be prepared out of equilibrium, as a pumped two-pocket state whose Fermi velocities cancel; under a static bias its linear weight even turns negative (SM).

\begin{figure}[t]
\includegraphics[width=\columnwidth]{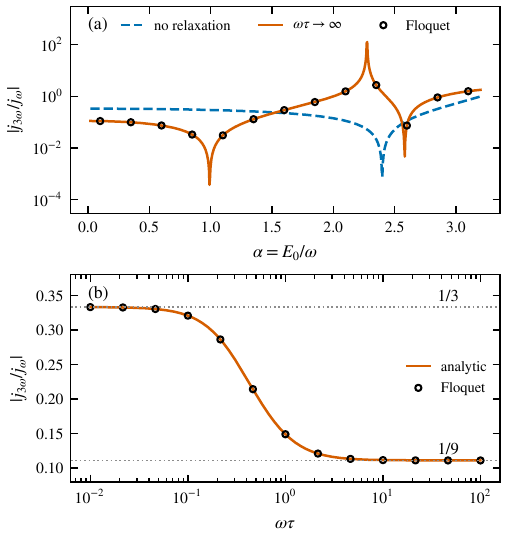}
\caption{The harmonic fingerprint. Third-to-first harmonic ratio (a)~versus $\alpha=E_0/\omega$, Eq.~(\ref{harm}) (dashed: coherent; solid: $\omega\tau\to\infty$), and (b)~versus $\omega\tau$ at weak field, Eq.~(\ref{ratio}). Points: independent Floquet solution. Peaks and dips in (a) are zeros of $j_\omega$ and $j_{3\omega}$.\label{f2}}
\end{figure}

\emph{A universal fingerprint.---}How would one see a current that starts at third order? We drive the chain with $E=E_0\cos\omega\tm$, $\alpha=E_0/\omega$, and let the occupations relax toward equilibrium with a time $\tau$, $(\partial_\tm+E\partial_k)f=-(f-f^0)/\tau$. The linear response vanishes at every frequency, and the current is cubic in the phase $b=a(\tm)-a(\tm-s)$ accumulated since the last collision. Without relaxation, $\sin^3\omega\tm=(3\sin\omega\tm-\sin3\omega\tm)/4$ gives a third-to-first harmonic ratio of $1/3$. In the steady state at $\omega\tau\to\infty$, averaging over the random phase of the last collision adds to the first harmonic and lowers the ratio to $1/9$. For the half-filled chain the harmonics are exact in $\alpha$,
\begin{align}
j_n&=\tfrac{t}{2\pi}\big[3J_n(\alpha)-J_n(3\alpha)\big]\ \ \text{(coherent)},\nonumber\\
j_n&=\tfrac{t}{2\pi}\big[3J_0(\alpha)J_n(\alpha)-J_0(3\alpha)J_n(3\alpha)\big]\ \ (\omega\tau\to\infty),\label{harm}
\end{align}
with $j(\tm)=\sum_{n\ \rm odd}j_n\sin n\omega\tm$. For any band with $D=0$ and $K\neq0$, the weak-field ratio of the complex amplitudes at arbitrary $\omega\tau$ is
\begin{equation}
\frac{j_{3\omega}}{j_\omega}=\frac{g_2g_3}{g_2g_1+2/(\tau^{-2}+\omega^2)},\qquad g_n=\frac1{\tau^{-1}-in\omega}, \label{ratio}
\end{equation}
whose modulus runs from $1/3$ ($\omega\tau\ll1$) to $1/9$ ($\omega\tau\gg1$) (Fig.~\ref{f2}). In an ordinary metal this ratio grows as $E_0^2$ and depends on the details of the band; here it is a number. Temperature does not erase the fingerprint but turns it into a crossover: with $j=D(T)a+Ka^3/6$, the ratio becomes a universal function of $E_0/(\sqrt{\omega^2+\tau^{-2}}\,a_c)$ and $\omega\tau$ (SM). On the lattice at $\alpha=0.1$ the third harmonic of the cubic chain still exceeds that of an ordinary chain twenty-five times at $T=10^{-2}t$.

\emph{Smearing restores $D$, always as $E_*^{2/3}$.---}Temperature is one way to broaden the Fermi points; coupling to a bath and disorder are two others, and they follow the same law. For wide-band fermion baths of width $\kappa$, the dc conductivity at $T=0$ obeys $\sigma_{\rm dc}\kappa=(2^{1/3}/\pi)\,t^{1/3}\kappa^{2/3}$, so $\sigma_{\rm dc}\propto\kappa^{-1/3}$ instead of the $\kappa^{-1}$ of an ordinary metal. For on-site disorder of strength $w$, balancing the cubic kinetic energy $t/\ell^3$ against the potential $w/\sqrt\ell$ averaged over $\ell$ sites gives the scales $\ell_w=(t/w)^{2/5}$ and $E_w=t(w/t)^{6/5}$. The density of states and the Lyapunov exponents collapse onto these scales for box and Gaussian disorder, the localization length is only $4.4\,\ell_w$, and the linear weight right after a field pulse extrapolates to $D_0\approx0.86\,E_w^{2/3}$ (SM). Each mechanism has its own energy $E_*$, and each restores a linear weight $\propto E_*^{2/3}$, the exponent being fixed by the inflection alone.

\emph{Interactions decide the fate.---}We now add a nearest-neighbor interaction $V\sum_in_in_{i+1}$. At the Lifshitz point the bare velocity vanishes, so $V$ is the only velocity scale and is never weak, as at the $z=2$ Lifshitz point~\cite{Wang23}. Time-dependent Hartree--Fock (TDHF) theory gives a first hint. For $V>0$ the Fock velocity $v^*=2V/\pi$ is exactly cancelled by the backflow, the long-wavelength mode sits at an exceptional point, and the only instability lies at $q=2k_F=\pi$, toward a commensurate charge-density wave [Fig.~\ref{f1}(d)]. Exact diagonalization of half-filled rings of up to $30$ sites, however, finds a finite Kohn curvature, $D_L\simeq0.1V$, with a Luttinger parameter $K_\rho$ that drifts down to about $1/2$ with size (SM). The question is which of the two survives in the thermodynamic limit.

\begin{figure*}[t]
\includegraphics[width=0.95\textwidth]{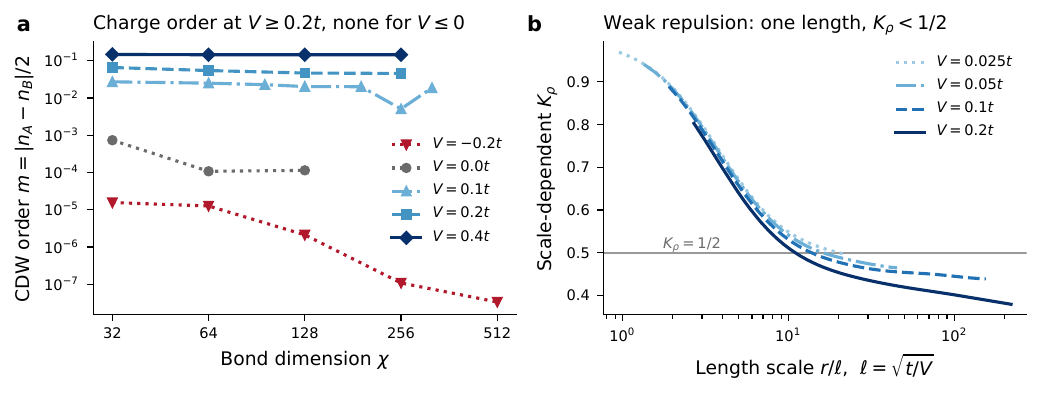}
\caption{Interactions decide the fate of the cubic metal. Infinite-system DMRG of the half-filled chain at the Lifshitz point ($t_3=t_1/3$). (a)~Staggered density $m$ versus bond dimension $\chi$: it converges for $V\geq0.2t$ (charge-density wave), vanishes for $V\le0$, and does not converge at $V=0.1t$. (b)~Scale-dependent Luttinger parameter $K_\rho(r)=r\,S(2\pi/r)$ from the density structure factor, versus $r/\ell$ with $\ell=\sqrt{t/V}$: the curves for different $V$ collapse and fall below $1/2$ (grey line), where umklapp scattering becomes relevant.\label{f4}}
\end{figure*}

A scaling argument and density-matrix renormalization group (DMRG) calculations without boundaries~\cite{TeNPy,McCulloch} answer it. At the cubic point every local interaction has scaling dimension $z-1=2$, and all couplings that $V$ generates near the Fermi points, the exchange velocity included, are proportional to $V$. Curvature $t/\ell^3$ and interaction $V/\ell$ then balance at a single length $\ell=\sqrt{t/V}$, and in units of $\ell$ the low-energy theory has no parameter left (SM). Weak repulsion therefore has no small parameter: the scale-dependent Luttinger parameter $K_\rho(r)$ must be a universal function of $r/\ell$, and its large-$r$ behavior decides the fate of the chain for every $V>0$ at once. Infinite-system DMRG confirms this collapse to within $5$--$7\%$ for $V=0.025t$ to $0.2t$ [Fig.~\ref{f4}(b)]. The universal curve falls from $K_\rho\approx1$ at $r\lesssim\ell$ through $1/2$ near $r\approx20\ell$ and keeps decreasing; extrapolated to $V\to0$ it is $0.50$ at $r=20\ell$ and $0.49$ at $30\ell$. Umklapp scattering therefore becomes relevant and opens a charge gap, but only on lengths of tens of $\ell$, and the single scale fixes the weak-coupling laws $\Delta\propto t(V/t)^{3/2}$ and $\xi\propto\sqrt{t/V}$. At stronger repulsion the order is directly visible: the staggered density $m=|n_A-n_B|/2$ converges with bond dimension to $0.143$ at $V=0.4t$, with a correlation length of $34$ sites, and reaches $m\approx0.04$ at $V=0.2t$, with correlation lengths above $100$ sites [Fig.~\ref{f4}(a)], far beyond the rings of exact diagonalization. The finite $D_L$ of small rings is therefore a finite-size effect: repulsion turns the cubic metal into a commensurate charge-density-wave insulator, not into an ordinary metal. For attraction the picture is the opposite: the Fock term makes the band nonmonotonic, the staggered density vanishes, and the correlation length grows with bond dimension, as in an ordinary metal. The pumped two-pocket state is unstable for either sign of $V$ (SM).

\emph{Outlook.---}The cleanest place to look for a cubic metal is a gas of spin-polarized fermions in an optical lattice. Such fermions have no s-wave contact interaction~\cite{BDZ,GrossBloch}, so the residual coupling can be made weak; the charge gap it opens then develops only on lengths of tens of $\sqrt{t/V}$ and lies far below experimental temperatures. Hopping beyond nearest neighbors can be engineered by periodic driving~\cite{Eckardt} and in synthetic lattices~\cite{Meier}, and Bloch oscillations, the natural way to apply a uniform field, are well established~\cite{BenDahan,Wilkinson}. The cubic regime needs $T\ll(a/1.9)^3t$, but the harmonic crossover can be resolved up to $T\approx10^{-2}t$; in a harmonic trap only the shell at half filling is tuned. A nonequilibrium route is to prepare population near both band edges, as in inverted distributions~\cite{Braun}. Through the Jordan--Wigner transformation the half-filled chain is also an XY spin chain with a four-spin term~\cite{Kurdadze}, in which $D$ becomes the spin Drude weight and $V$ an Ising coupling. Open are a direct observation of the charge gap at weak repulsion, which develops only on scales of thousands of sites, whether retuning the hoppings restores $D=0$ with interactions, and what interactions do in higher dimensions. The broader lesson is that Kohn's criterion, applied order by order, can sort states that its linear form puts in the same box.

\begin{acknowledgments}
We acknowledge funding from the DFG Priority Programme SPP 2137 ``Skyrmionics'' (Project LO 1659/8-1), Project No.~328545488 -- CRC/TRR 227 (Project B12), and the German Excellence Strategy EXC 3112/1 -- 533767171 (Center for Chiral Electronics). The authors disclose the use of AI tools to assist with drafting and refining portions of the manuscript based on author-provided scientific ideas and context that were critically reviewed, verified, and revised.
\end{acknowledgments}


\end{document}


\title{Supplemental Material for ``Cubic metals: a blind spot of Kohn's criterion and the charge order that closes it''}
\author{Karim Rezouali}
\affiliation{Laboratoire de Physique Th\'eorique, Facult\'e des Sciences Exactes, Universit\'e de Bejaia, 06000 Bejaia, Alg\'erie}
\author{Selcuk S\"{o}zeri}
\affiliation{Institute of Physics and Halle-Berlin-Regensburg Cluster of Excellence CCE, Martin-Luther-University Halle-Wittenberg, 06099 Halle (Saale), Germany}
\affiliation{Faculty of Physics and CENIDE, University of Duisburg-Essen, D-47053 Duisburg, Germany}
\author{Samir Lounis}
\affiliation{Institute of Physics and Halle-Berlin-Regensburg Cluster of Excellence CCE, Martin-Luther-University Halle-Wittenberg, 06099 Halle (Saale), Germany}
\date{\today}
\maketitle

\section{Derivation of Eq.~(4) and its corollary}
Let $\varepsilon_{\bm k}=t(\phi_{\bm k}-\mu)^3$ with $t>0$ and $\phi=\mu$ a regular closed Fermi surface. $\varepsilon$ is monotonic in $\phi$, so the ground state is the Fermi sea $\phi<\mu$. For a direction $\bm u$, $K(\bm u)=\int_{\phi<\mu}\frac{d^dk}{(2\pi)^d}(\bm u\cdot\nabla)^4\varepsilon$ and $D_{ij}u_iu_j=\int_{\phi<\mu}\frac{d^dk}{(2\pi)^d}(\bm u\cdot\nabla)^2\varepsilon$. Gauss's theorem with outward normal $\nabla\phi/|\nabla\phi|$ turns the first into $\oint\frac{dS}{(2\pi)^d}\,\frac{\bm u\cdot\nabla\phi}{|\nabla\phi|}(\bm u\cdot\nabla)^3\varepsilon$ and the second into the same expression with $(\bm u\cdot\nabla)\varepsilon$; the zone-boundary contributions cancel by periodicity. On $\phi=\mu$, $(\bm u\cdot\nabla)\varepsilon=3t(\phi-\mu)^2(\bm u\cdot\nabla\phi)=0$, which gives $D=0$, and $(\bm u\cdot\nabla)^3\varepsilon=6t(\bm u\cdot\nabla\phi)^3$ because every other term retains a factor $\phi-\mu$. This is Eq.~(4). The integrand is nonnegative and vanishes identically only if $\bm u$ is tangent to the Fermi surface everywhere, which is impossible for a closed surface that encloses pockets; an open Fermi surface that wraps around the Brillouin zone can have $K(\bm u)=0$ (e.g.\ $\phi=-\cos k_x$ in $d=2$ with $\bm u=\hat{\bm y}$), which is why such surfaces are excluded.

For the thermal corollary, $D_{ij}(T)=\int\frac{d^dk}{(2\pi)^d}(-F')\partial_i\varepsilon\,\partial_j\varepsilon=\int d\epsilon(-F')\oint\frac{dS_\epsilon}{(2\pi)^d}\frac{\partial_i\varepsilon\,\partial_j\varepsilon}{|\nabla\varepsilon|}$. With $\nabla\varepsilon=3t(\epsilon/t)^{2/3}\nabla\phi$ one has $\partial_i\varepsilon\,\partial_j\varepsilon/|\nabla\varepsilon|=3t^{1/3}|\epsilon|^{2/3}\partial_i\phi\,\partial_j\phi/|\nabla\phi|$, and to leading order in $T$ the surface $\varepsilon=\epsilon$ may be replaced by $\phi=\mu$, giving $D_{ij}(T)\simeq3t^{1/3}A_{ij}\int d\epsilon(-F')|\epsilon|^{2/3}$ with $A_{ij}=\oint\frac{dS}{(2\pi)^d}\frac{\partial_i\phi\,\partial_j\phi}{|\nabla\phi|}$.

\emph{Remarks.} For $\phi=-\sum_i\cos k_i$ the band is a hopping model reaching third neighbors along lattice paths; direct evaluation on square and cubic lattices reproduces Eq.~(4) and $D\to0$ (square-lattice $K$ changes by $0.1\%$ between $1000^2$ and $3000^2$ grids). For a multiband Hamiltonian $h_{\bm k}$, $H_{\bm k}=t(h_{\bm k}-\mu)^3$ keeps the eigenvectors and maps $E_n\to t(E_n-\mu)^3$, so the adiabatic weight vanishes for all partially filled bands. This construction  does not apply to empty or filled bands ($K=0$) or when $\nabla\phi=0$ on the Fermi surface.

\section{Half-filled chain: thermal asymptotics}
For general filling, $\varepsilon_k=t(\cos k_0-\cos k)^3$ with $|k|<k_0$ filled gives, exactly at all $a$,
\begin{equation}
j(a)=\frac t\pi\Big[3c^2s\sin a(1-\cos a)^2+s^3\sin^3a\Big],\quad K=\frac{6ts^3}{\pi},
\end{equation}
with $c=\cos k_0$, $s=\sin k_0$; at half filling $j=(t/\pi)\sin^3a$. For $t_3>t_1/3$ near the Lifshitz point, $D\simeq10(3t_3-t_1)/\pi$, and for $t_3<t_1/3$ the cubic term wins for $a^2>2(t_1-3t_3)/t$.

\begin{figure}[htbp]
\includegraphics[width=\columnwidth]{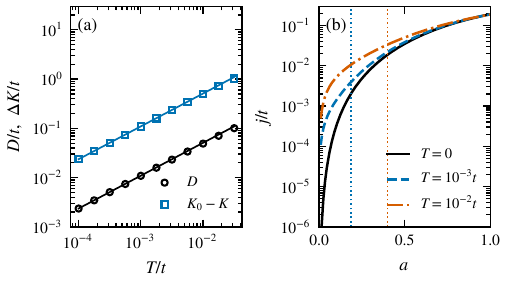}
\caption{Thermal crossover at half filling. (a)~$D(T)$ and the reduction $K_0-K(T)$; the points are parallel with slope $2/3$ and offset factor $10$. (b)~Collisionless current at fixed thermal populations; dotted lines mark $a_c$.\label{s0}}
\end{figure}

Near $k=\pm\pi/2$, $\varepsilon\simeq tx^3$, $v\simeq3tx^2$, $\partial_k^4\varepsilon\simeq-60\,tx$, and $|v|=3t^{1/3}|\varepsilon|^{2/3}$. With two Fermi points,
\begin{align}
D&=\sum_i\int\frac{d\varepsilon}{2\pi}(-F')|v|=\frac{3t^{1/3}}{\pi}\int d\varepsilon(-F')|\varepsilon|^{2/3}\nonumber\\
&=\frac{3t^{1/3}}{\pi}\cdot\frac43\Gamma(\tfrac23)\eta(\tfrac23)T^{2/3}=\frac4\pi\Gamma(\tfrac23)\eta(\tfrac23)\,t^{1/3}T^{2/3},
\end{align}
where $\int d\varepsilon(-F')|\varepsilon|^{2/3}=2\cdot\frac23\int_0^\infty\varepsilon^{-1/3}F\,d\varepsilon$ and $\int_0^\infty u^{s-1}F(u)\,du=\Gamma(s)\eta(s)T^{s}$ at $s=2/3$. Numerically $\Gamma(2/3)=1.35412$ and $\eta(2/3)=(1-2^{1/3})\zeta(2/3)=(-0.25992)(-2.44758)=0.63618$ (confirmed by the Abel-summed alternating series $\sum_{n\ge1}(-1)^{n-1}n^{-2/3}$), so the coefficient is $1.09684$; direct quadrature of $D(T)=\dk(-F')v_k^2$ gives $1.09676$ at $T=10^{-6}t$. For $K$,
\begin{align}
\Delta K&=\sum_i\int\frac{dx}{2\pi}[F(tx^3)-\Theta(-x)](-60\,tx)\nonumber\\
&=-\frac{40}{\pi}\Gamma(\tfrac23)\eta(\tfrac23)\,t^{1/3}T^{2/3}=-10D(T),
\end{align}
using $\int dx\,[F(tx^3)-\Theta(-x)]\,x=2\int_0^\infty xF(tx^3)\,dx=\frac23t^{-2/3}\Gamma(\tfrac23)\eta(\tfrac23)T^{2/3}$. The crossover phase is $a_c=\sqrt{6D/K}\to1.856\,(T/t)^{1/3}$; direct numerics give $a_c/T^{1/3}=1.904$ and $1.866$ at $T=10^{-3}t$ and $10^{-4}t$ (Fig.~\ref{s0}).

\section{Two-pocket state}
\begin{figure}[htbp]
\includegraphics[width=0.9\columnwidth]{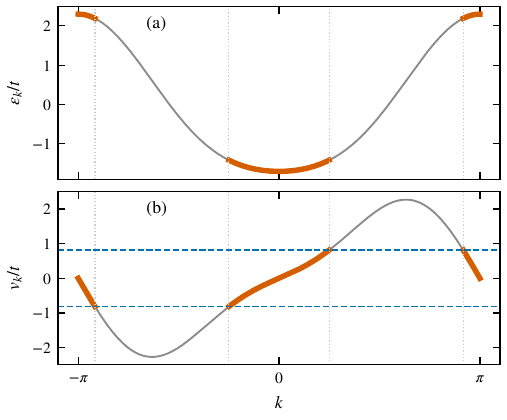}
\caption{(a)~Band and (b)~velocity of the two-pocket state at the reference point. Thick: occupied states; dashed: the common Fermi velocity $\pm v$.\label{s1}}
\end{figure}

\begin{figure}[htbp]
\includegraphics[width=\columnwidth]{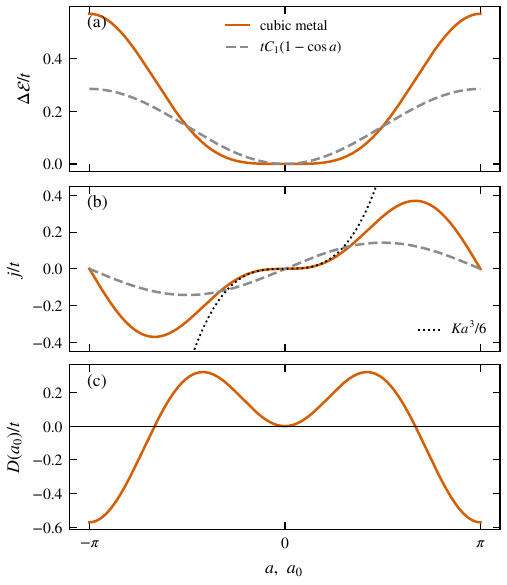}\\[4pt]
\includegraphics[width=\columnwidth]{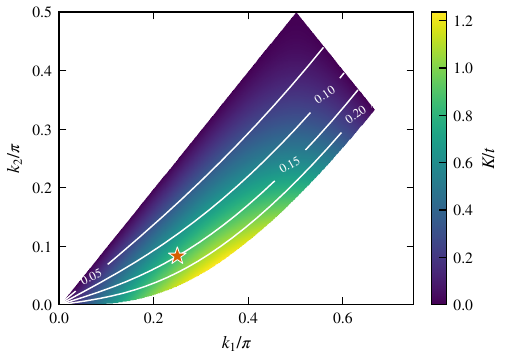}
\caption{Top: energy, current and biased Drude weight of the two-pocket state; dashed: $\Delta\mathcal E=tC_1(1-\cos a)$ and its current. Bottom: $K/t$ on the manifold $D=0$ ($k_1>k_2$, $k_1+k_2<\pi$, monotonic band); white lines: $\lambda_*$; star: reference point.\label{s2}}
\end{figure}

With $C_m=\dk f_k\cos mk=[\sin mk_1+(-1)^m\sin mk_2]/\pi m$, $\mathcal E(a)=-2tC_1\cos a+2\lambda tC_2\cos2a$ and $D=2tC_1-8\lambda tC_2$. At $D=0$, $\Delta\mathcal E=tC_1(1-\cos a)^2$, $j=2tC_1\sin a(1-\cos a)$, $K=6tC_1$, and the biased weight is $D(a_0)=\partial_a^2\Delta\mathcal E|_{a_0}=2tC_1(1-\cos a_0)(1+2\cos a_0)$, negative for $|a_0|>2\pi/3$. The reference point $k_1=\pi/4$, $k_2=\pi/12$ has density $1/3$, $\lambda_*=0.14943$, $v=0.8165\,t$, $C_1=0.14269$. Figures~\ref{s1} and \ref{s2} show the state and the exact response; the $D=0$ manifold is a two-parameter family with $K>0$ (Fig.~\ref{s2}b).

\emph{Pump resolution.} For logistic smearing $f=[1+e^{(|k|-k_1)v/\delta E}]^{-1}$ at each Fermi point at the reference point, $D/(\delta E/v)^2=1.41,1.40,1.15,0.40$ for $\delta E/t=0.01,0.02,0.05,0.1$ (grid of $2\times10^6$ momenta), so $D\simeq1.4\,t(\delta E/v)^2$ for $\delta E\lesssim0.02t$ and the linear term is smaller than the cubic one for $a\gtrsim3\,\delta E/v$. This is a numerical estimate for one smearing profile.

\emph{Elastic disorder.} For a monotonic band the two-pocket distribution is a nonmonotonic function of energy, so elastic collisions do not relax it. For short-range disorder in the Born approximation the relaxation time depends on energy only through $|v|$ and is equal at all four Fermi points, so the Boltzmann linear conductivity (the signed sum of $|v|\tau/(1-i\omega\tau)$) vanishes; finite-range disorder restores it.


\section{Harmonics with relaxation}
The relaxation-time solution is $f_k(\tm)=\int_0^\infty\frac{ds}\tau e^{-s/\tau}f^0_{k-a(\tm)+a(\tm-s)}$, so $j(\tm)=\int_0^\infty\frac{ds}\tau e^{-s/\tau}j_0(a(\tm)-a(\tm-s))$ with $j_0(b)=Kb^3/6+O(b^5)$ for $D=0$.

\emph{Coherent and phase-averaged harmonics.} With $a=\alpha\sin\phi$, $\phi=\omega\tm$, $\sin ma=2\sum_{n\,\rm odd}J_n(m\alpha)\sin n\phi$. For the half-filled chain $j=(t/4\pi)[3\sin a-\sin3a]$, which gives the coherent harmonics of Eq.~(7); for the two-pocket current $j=2tC_1[\sin a-\tfrac12\sin2a]$ it gives $j_n=4tC_1[J_n(\alpha)-\tfrac12J_n(2\alpha)]$. In the steady state at $\omega\tau\to\infty$ the average over the uniformly distributed phase of $a'=\alpha\sin\phi'$ gives $\langle\sin m(a-a')\rangle=J_0(m\alpha)\sin ma$, so each $J_n(m\alpha)$ acquires a factor $J_0(m\alpha)$. At small $\alpha$, $J_1(x)\simeq x/2-x^3/16$, $J_3(x)\simeq x^3/48$, $J_0(x)\simeq1-x^2/4$: the coherent ratio is $|3J_3(\alpha)-J_3(3\alpha)|/|3J_1(\alpha)-J_1(3\alpha)|=(\alpha^3/2)/(3\alpha^3/2)=1/3$, while with the $J_0$ factors $3J_0(\alpha)J_1(\alpha)-J_0(3\alpha)J_1(3\alpha)\simeq9\alpha^3/2$, giving $1/9$.

\emph{Arbitrary $\omega\tau$.} Write $a(\tm)-a(\tm-s)=\mathrm{Im}\,u$, $u=\alpha e^{i\omega\tm}(1-z)$, $z=e^{-i\omega s}$, and use $(\mathrm{Im}\,u)^3=\frac14[3\,\mathrm{Im}(u^2u^*)-\mathrm{Im}(u^3)]$. With $\langle\cdot\rangle$ the average over $s$ with weight $e^{-s/\tau}/\tau$ and $A_n=\langle e^{-in\omega s}\rangle=(1+in\omega\tau)^{-1}$,
\begin{align}
j(\tm)=\frac{K\alpha^3}{24}\Big\{&3\,\mathrm{Im}\big[e^{i\omega\tm}\langle(1-z)^2(1-\bar z)\rangle\big]\nonumber\\
&-\mathrm{Im}\big[e^{3i\omega\tm}\langle(1-z)^3\rangle\big]\Big\},
\end{align}
with $\langle(1-z)^3\rangle=1-3A_1+3A_2-A_3=6(i\omega\tau)^3/[(1+i\omega\tau)(1+2i\omega\tau)(1+3i\omega\tau)]$ and $\langle(1-z)^2(1-\bar z)\rangle=3-3A_1+A_2-A_1^*$. Hence, with $g_n=(1/\tau-in\omega)^{-1}$ and $E_0=\alpha\omega$, $|j_{3\omega}|=(KE_0^3/4)|g_1g_2g_3|$ and, using the identity $|3-3A_1+A_2-A_1^*|=2\omega^3|g_1|^2|g_2+2g_1^*|$, $|j_\omega|=(KE_0^3/4)|g_1|\,|g_1g_2+2|g_1|^2|$. Their ratio is Eq.~(8), with complex amplitudes defined by $j(\tm)=\mathrm{Re}\sum_{n>0}j_{n\omega}e^{-in\omega\tm}$; the term $2|g_1|^2=2/(\tau^{-2}+\omega^2)$ comes from the $u^2u^*$ contribution. For $\omega\tau\to0$ both combinations are $\simeq6(\omega\tau)^3$ in modulus and the ratio is $1/3$; for $\omega\tau\to\infty$, $A_n\to0$ and it is $\frac13\cdot\frac13=1/9$. All identities were checked numerically against a Floquet solution (agreement to $10^{-9}$ for truncations of $40$, $60$, $80$ harmonics).

\begin{figure*}[t]
\includegraphics[width=0.95\textwidth]{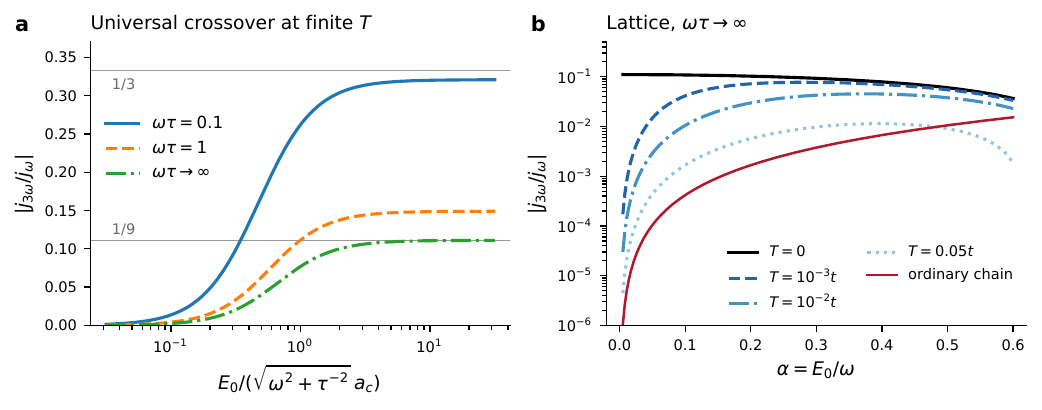}
\caption{Third-harmonic ratio at finite temperature. (a)~Continuum, universal function of the effective field for three values of $\omega\tau$; grey lines: $1/3$ and $1/9$. (b)~Half-filled lattice chain at $\omega\tau\to\infty$ for four temperatures, compared with an ordinary chain ($t_3=0$).\label{s6}}
\end{figure*}

\emph{Finite temperature.} With thermal populations the zero-temperature current $j_0(b)$ of the half-filled chain becomes $j_0(b,T)=2t_1C_1\sin b+6t_3C_3\sin3b$, $C_m=\dk F(\varepsilon_k)\cos mk$, exactly on the lattice. Near the Fermi points $\int dx\,[F(tx^3)-\Theta(-x)]$ and $\int dx\,[F(tx^3)-\Theta(-x)]x^2$ vanish by symmetry, so in the continuum $j_0(b,T)=D(T)\,b+(t/\pi)b^3$ with no other terms to leading order in $T$; on the lattice this holds to $1$--$2\%$ at $T=10^{-3}t$ for $b\le4a_c$. Adding the linear term to Eq.~(S3), the first harmonic acquires $D\alpha\,(1-A_1)$, and with $u=\alpha/a_c$, $a_c=\sqrt{6D/K}$,
\begin{equation}
\Big|\frac{j_{3\omega}}{j_\omega}\Big|=\frac{|1-3A_1+3A_2-A_3|}{\big|4(1-A_1)/u^2+3(3-3A_1+A_2-A_1^*)\big|},
\end{equation}
a universal function of the effective field $u|1-A_1|=E_0/(\sqrt{\omega^2+\tau^{-2}}\,a_c)$ and of $\omega\tau$ (Fig.~\ref{s6}a). It reaches half of its large-field limit ($0.321$, $0.149$, $1/9$ for $\omega\tau=0.1$, $1$, $\infty$) at an effective field of $0.47$, $0.59$, $0.67$. On the lattice, the phase-averaged ($\omega\tau\to\infty$) harmonics follow from $j_0(b,T)$ as in Eq.~(7), each term carrying its own $J_0(m\alpha)J_n(m\alpha)$. For an ordinary chain ($t_3=0$) the ratio $|J_3(\alpha)/J_1(\alpha)|$ does not depend on $T$; at $\alpha=0.1$ the cubic chain exceeds it by factors of $262$, $99$, $25$ and $4.0$ at $T=0$, $10^{-3}t$, $10^{-2}t$ and $0.05t$ (Fig.~\ref{s6}b), where $a_c=0.19$, $0.46$ and $1.19$ at the three finite temperatures.

\begin{figure}[htbp]
\includegraphics[width=\columnwidth]{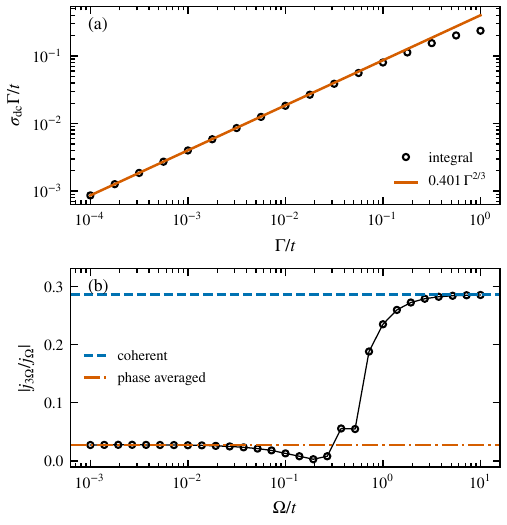}
\caption{Half-filled chain with fermion baths at $T=0$. (a)~$\sigma_{\rm dc}\kappa$ and the $\kappa^{2/3}$ law (the axis labels write the bath width $\kappa$ as $\Gamma$). (b)~Harmonic ratio versus drive frequency at $\alpha=0.8$, $\kappa\ll\Omega$; horizontal lines are the two analytic limits of Eq.~(7).\label{s3}}
\end{figure}

\emph{Baths.} Coupling each site to an independent wide-band fermion bath with occupation $F(\omega)$ and width $\kappa$ gives exactly~\cite{Jauho} $n_k(\tm)=\kappa\int\frac{d\omega}{2\pi}F(\omega)|G_k(\omega,\tm)|^2$, $G_k=\int_0^\infty ds\,e^{(i\omega-\kappa/2)s-i\int_{\tm-s}^{\tm}\varepsilon_{k+a(\tm')}d\tm'}$. In a static weak field $\sigma_{\rm dc}=\dk v_k^2\int\frac{d\omega}{4\pi}(-F')A_k^2$, $A_k=\kappa/[(\omega-\varepsilon_k)^2+\kappa^2/4]$, and at $T=0$, half filling,
\begin{align}
\sigma_{\rm dc}\kappa&\simeq\frac{3\cdot2^{7/3}}{4\pi^2}\Gamma(\tfrac56)\Gamma(\tfrac76)\,t^{1/3}\kappa^{2/3}\nonumber\\
&=\frac{2^{1/3}}{\pi}\,t^{1/3}\kappa^{2/3}\approx0.401\,t^{1/3}\kappa^{2/3}
\end{align}
(on the left $\kappa$ is the width; $\Gamma(\cdot)$ is the gamma function). To derive it, at $T=0$ one has $-F'=\delta(\omega)$; near each Fermi point $\varepsilon=tx^3$, $v=3tx^2$, and with $x=(\kappa/2t)^{1/3}u$ and $\int_{-\infty}^\infty u^4(1+u^6)^{-2}du=\frac13\Gamma(\frac56)\Gamma(\frac76)$ the two Fermi points give $\sigma_{\rm dc}\kappa=12\cdot2^{-5/3}\pi^{-2}\Gamma(\tfrac56)\Gamma(\tfrac76)t^{1/3}\kappa^{2/3}$, identical to the prefactor above; since $\Gamma(\frac56)\Gamma(\frac76)=\pi/3$, it equals $2^{1/3}/\pi$. Hence $\sigma_{\rm dc}\propto\kappa^{-1/3}$, in contrast to $\kappa^{-1}$ for an ordinary metal (Fig.~\ref{s3}a). For periodic drive at frequency $\Omega$ (the $\omega$ of the main text; here $\omega$ is the bath energy) with $\kappa\ll\Omega$, $n_k=\sum_m|c_{km}|^2F(\bar\varepsilon_k+m\Omega)$~\cite{Tsuji}. If $\Omega$ exceeds the energy excursion of the states near the Fermi points ($\sim t\alpha^3$) only $m=0$ survives and the coherent harmonics result; if $\Omega\ll t\alpha^3$, $n_k=\langle f^0_{k+a'}\rangle_{a'}$ and the current is the phase average. At $\alpha=0.8$ (Fig.~\ref{s3}b), $t\alpha^3=0.51\,t$, and the two limits of Eq.~(7) are $0.285$ (coherent) and $0.027$ (phase average); the weak-field value $1/9$ needs $\alpha\lesssim0.24$ and hence $\Omega\ll0.014t$. Bath-model harmonic ratios converge more slowly (grids of $1.2\times10^4$ to $1.9\times10^5$ momenta agree to $0.6\%$ for $\Omega\ge0.03t$ and to about $2\%$ at $10^{-3}t$).

\section{Elastic disorder}
On-site energies $U_n$ with zero mean and variance $w^2$ (uniform or Gaussian) are added to the half-filled chain; near $k=\pm\pi/2$, $\varepsilon\simeq\pm tx^3$. Balancing the cubic kinetic energy $t/\ell^3$ against the rms $w/\sqrt\ell$ of the on-site potential averaged over $\ell$ sites (variance $w^2/\ell$, so $\ell^{5/2}=t/w$) gives $\ell_w=(t/w)^{2/5}$, $E_w=t(w/t)^{6/5}$ (an ordinary Fermi point has no such scale). This Imry--Ma-type estimate reproduces the width $\eta_s=(2w^2/3)^{3/5}\propto w^{6/5}$ of the self-consistent Born approximation below and the fitted exponents $0.400$--$0.403$ of the $\gamma_i$ versus $w$ at $E=0$. We set $t=1$.

\begin{figure*}[t]
\includegraphics[width=\textwidth]{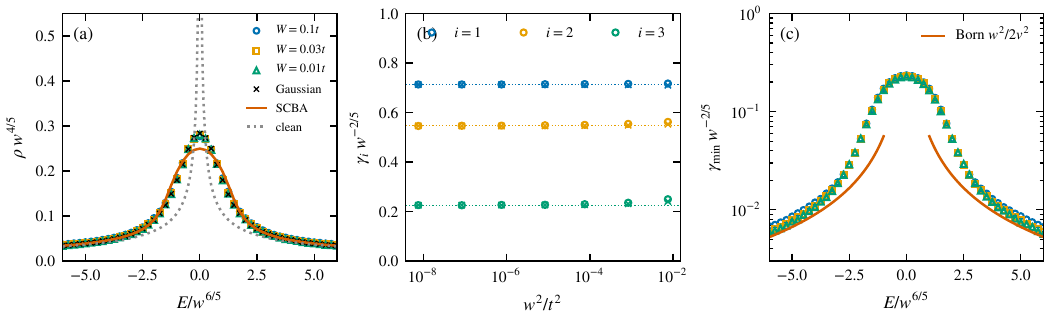}\\[4pt]
\includegraphics[width=\textwidth]{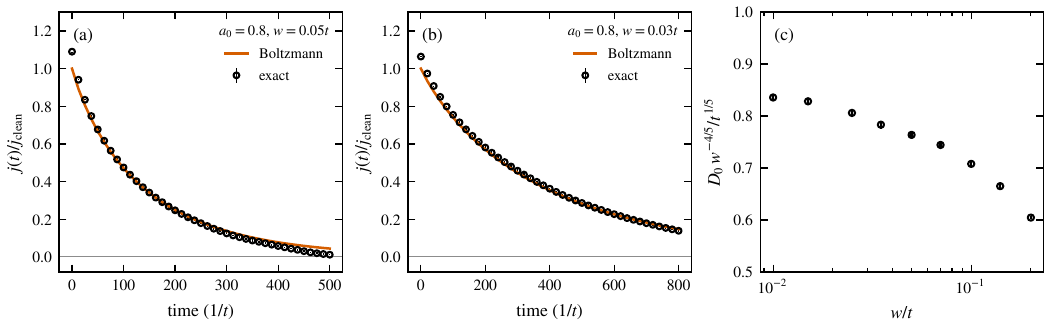}
\caption{Top: density of states in scaling form (box disorder of three widths, Gaussian crosses, SCBA, clean band); Lyapunov exponents at $E=0$ divided by $w^{2/5}$; smallest exponent versus $E/E_w$ with the weak-scattering result. Bottom: current after a field pulse $a_0=0.8$ normalized to its clean value (exact evolution and $j_B$), and short-time weight $D_0w^{-4/5}$.\label{s4}}
\end{figure*}

\emph{Density of states.} The clean density of states is $\rho_0=|E|^{-2/3}/3\pi$. The self-consistent Born approximation $\Sigma=w^2\dk(E-\Sigma-\varepsilon_k)^{-1}$ at $E=0$ gives, with $\Sigma=-i\eta_s$ and $\int dy/(1+y^6)=2\pi/3$, $\eta_s^{5/3}=2w^2/3$ and $\rho_{\rm SCBA}(0)=(2/3)^{3/5}w^{-4/5}/\pi\approx0.250\,w^{-4/5}$. The exact density of states, from the inertia of the banded matrix $H-E$ for long chains, collapses onto $\rho=w^{-4/5}R(E/E_w)$ (Fig.~\ref{s4}, top left) with $R(0)=0.282(3)$ ($13\%$ above SCBA at the center).

\emph{Localization.} The three positive Lyapunov exponents of the $6\times6$ transfer matrix~\cite{MK} scale at $E=0$ as $\gamma_i=c_iw^{2/5}$ (Fig.~\ref{s4}, top middle) with $c_1=0.713$, $c_2=0.546$, $c_3=0.226$ (same for both distributions within $0.2\%$), so $\xi=1/\gamma_3\approx4.4\,w^{-2/5}$ ($\approx115$ sites for a box of width $10^{-3}t$). Away from the center $\gamma_3=w^{2/5}\Phi(E/E_w)$; (Fig.~\ref{s4}, top right) for $|E|\gg E_w$ weak-scattering theory gives $\gamma_3=w^2/2v^2$ with $v=3|E|^{2/3}(1-|E|^{2/3})^{1/2}$, which the numerics exceed by $6\text{--}12\%$ (depending on $w$ and the sign of $E$), $2\%$, $0.3\%$ at $6$, $10$, $80\,E_w$.

\emph{Pulse decay.} After a phase pulse $0\to a_0$ the distribution immediately after the pulse is $f^0_{q-a_0}$ and the golden-rule rate for $q\to-q$ scattering is $w^2/|v_q|$ ($2\pi w^2$ times the density $1/2\pi|v_q|$ of the single final state $-q$ at the same energy; the $1/|v|$ \emph{is} the density-of-states factor, so no further one appears), the odd part of the distribution decays twice as fast, and $j_B(\tm)=\int\frac{dq}{2\pi}f^0_{q-a_0}v_qe^{-2w^2\tm/|v_q|}$. The current-carrying states have $v\approx3a_0^2$, giving a lifetime $\tau\approx3a_0^2/2w^2$; the semiclassical description requires $a_0\gg w^{2/5}$. Against exact evolution of the many-body ground state on disordered rings of $1600$ sites (four realizations; Fig.~\ref{s4}, bottom left and middle): for $a_0=0.8$, $w=0.03$ the difference is at most $2.6\%$ for $100\le\tm\le500$ (statistical error $\approx2\%$ at $\tm=500$) and $6\%$ at $\tm=800$; for $w=0.05$ it is within $3\%$ for $100\le\tm\le250$, after which the exact current falls below $j_B$ (coherent backscattering toward localization). At $\tm=0$ the exact current exceeds the clean value by $6$--$9\%$ since the initial state is the disordered ground state.

\emph{Short-time weight and conductivity.} Immediately after a weak pulse $j=D_0a_0$ with $D_0=\langle\partial_a^2H\rangle/L$ in the disordered ground state; the smearing $\delta q\sim w^{2/5}$ regenerates $D_0\sim w^{4/5}=E_w^{2/3}$, and rings of $1600$--$2400$ sites give $D_0w^{-4/5}=0.71$, $0.81$, $0.84$ at $w=0.1$, $0.025$, $0.01$ (Fig.~\ref{s4}, bottom right) (still rising slowly; we estimate $\approx0.86$ for $w\to0$, with a systematic uncertainty of a few percent from the ring length, see Numerical methods). This $D_0$ governs times shorter than the scattering time; it is not the Kohn weight of the infinite disordered ring, which vanishes by localization. For $E_w\ll T\ll t$ the transport time is $\tau=|v|/2w^2$ and
\begin{equation}
\sigma_{\rm dc}=\int\!\frac{dq}{2\pi}(-F')v_q^2\tau_q\simeq\frac9\pi\Gamma(\tfrac73)\eta(\tfrac43)\frac{T^{4/3}}{w^2}\approx2.53\frac{T^{4/3}}{w^2},
\end{equation}
obtained with $\tau=|v|/2w^2$, $v=3|\epsilon|^{2/3}$ and $\int\frac{dq}{2\pi}=\sum_{\rm 2\ FP}\int\frac{d\epsilon}{2\pi|v|}$, i.e.\ $\sigma_{\rm dc}=\frac{9}{2\pi w^2}\int d\epsilon(-F')|\epsilon|^{4/3}$ with $\int d\epsilon(-F')|\epsilon|^{4/3}=2\Gamma(\tfrac73)\eta(\tfrac43)T^{4/3}$; a semiclassical estimate (no quantum interference) that was not tested against exact finite-temperature transport.

\section{Interactions}
\emph{Cancellation.} With $v_i^*=v_{k_i}+2VC_1\sin k_i$, Fermi points $k_i=(k_1,-k_1,\pi-k_2,\pi+k_2)$, orientations $s_i=(1,-1,-1,1)$ and $F_{ij}=2V[1-\cos(k_i-k_j)]$, with $t=1$: $v_k=2\sin k-4\lambda\sin2k$ is odd, so $\sum_is_iv_{k_i}=2(a_1-a_3)=4[(\sin k_1-\sin k_2)-2\lambda(\sin2k_1+\sin2k_2)]=2\pi D$; the Fock correction is $2VC_1\sum_is_i\sin k_i=4\pi VC_1^2$; and $\sum_{ij}s_is_j[1-\cos(k_i-k_j)]=(\sum_is_i)^2-|\sum_js_je^{ik_j}|^2=-4(\sin k_1-\sin k_2)^2$, which gives $-4\pi VC_1^2$ after multiplication by $2V/2\pi$. Hence $\sum_{ij}s_iM_{ij}/2\pi=D$.

\emph{Long-wavelength modes.} Let $\bar i$ be the partner of $i$ under $k\to-k$. Then $v^*_{\bar i}=-v^*_i$, $s_{\bar i}=-s_i$, $F_{\bar i\bar j}=F_{ij}$, so $MP=-PM$ with the swap matrix $P$; $M^2$ is block diagonal in the sectors $\bm u=(x,\sigma x,y,\sigma y)$, and $M$ maps sector $\sigma$ to $-\sigma$ with $2\times2$ blocks $A_\sigma=W+\sigma Y+Z$, $W=\mathrm{diag}(v_1,v_2)$, $Y=\frac1{2\pi}\left(\begin{smallmatrix}-F_{12}&F_{14}\\-F_{14}&F_{34}\end{smallmatrix}\right)$, $Z=\frac1{2\pi}\left(\begin{smallmatrix}0&-F_{13}\\F_{13}&0\end{smallmatrix}\right)$. To first order in $V$, $A_{-\sigma}A_\sigma\simeq W^2+[W,Y]+\{W,Z\}$ (the same in both sectors); the four eigenvalues of $M$ are $\pm\omega_\pm/q$ with $\omega_\pm^2$ the eigenvalues of this block, which at $D=0$ form a complex-conjugate pair (hence growth), and their eigenvectors are mixtures of the $\sigma=\pm1$ sector vectors, since $M$ maps one sector to the other. The eigenvalues are $\frac{v_1^2+v_2^2}2\pm v\sqrt{(v_1-v_2)^2-(F_\times/\pi)^2}$, $F_\times=F_{13}=2V[1+\cos(k_1+k_2)]$, i.e.\ $(\omega/q)^2$. At $D=0$, $v_1-v_2=2\pi VC_1^2$ and
\begin{equation}
\frac{\Gamma_q}{q}=\frac{|V|}2\sqrt{\Big[\frac{2(1+\cos(k_1+k_2))}{\pi}\Big]^2-(2\pi C_1^2)^2},
\end{equation}
which equals $0.4732\,|V|$ at the reference point. The argument of the square root is positive for every $D=0$ state with $k_1>k_2$, $k_1+k_2<\pi$ and $|4\lambda_*|<1$: with $\bar s=(k_1+k_2)/2$, $d=(k_1-k_2)/2$, $\lambda_*=\sin d/(4\sin\bar s\cos2d)$; if $d\ge\pi/4$ either $\lambda_*$ diverges or $|4\lambda_*|<1$ would require $\sin d<\sin\bar s\,|\cos2d|\le2\sin^2d-1$, impossible, so $d<\pi/4$, and positivity reduces to $2\cos^2\bar s\,(1-2\sin^2d)>0$. We verified numerically that $MP+PM=0$ to machine precision and that the reduced matrix reproduces the eigenvalues of $M^2$ ($0.66893\mp0.00772i$ at $V=0.01t$; first-order formula $0.66892\mp0.00774i$). Away from $D=0$ the unstable region is the wedge $|D+2VC_1^2|<2|V|[1+\cos(k_1+k_2)]/\pi^2$.

\begin{figure*}[t]
\includegraphics[width=0.45\textwidth]{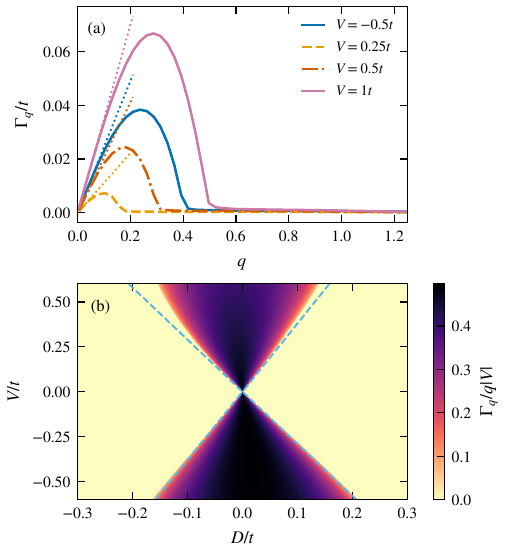}\hfill
\includegraphics[width=0.45\textwidth]{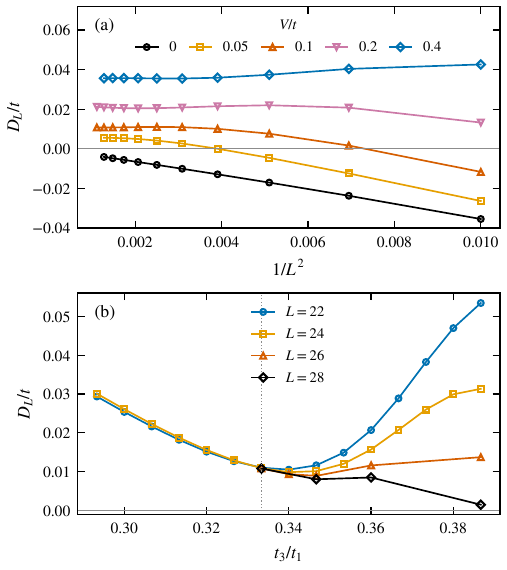}
\caption{Left: TDHF growth rate of the two-pocket state at $D=0$ ($N=2400$; dotted: long-wavelength result) and long-wavelength growth rate in the $(D,V)$ plane. Right: exact diagonalization, $D_L$ at $t_3=t_1/3$ versus $L^{-2}$ and $D_L$ versus $t_3$ at $V=0.1t$.\label{s5}}
\end{figure*}

\emph{Finite wave number.} The full lattice kernel $\omega\rho_k=(E_{k+q}-E_k)\rho_k+\frac{f_k-f_{k+q}}N\sum_{k'}[V_q-V_{k-k'}]\rho_{k'}$, $V_p=2V\cos p$, with Hartree--Fock energies $E_k$, is diagonalized directly (Fig.~\ref{s5}, left). Instability is confined to $q<q_c$ with $q_c\approx0.17,0.30,0.49$ for $V/t=0.25,0.5,1$ and $0.40$ for $V/t=-0.5$; beyond $q_c$ a residual growth rate scales as $1/N$ (discretization artifact); an equilibrium Fermi sea used as a control is stable, and growth rates change by less than $0.03\%$ when $N$ is doubled twice.

\emph{Ground state.} For $V>0$ the half-filled Fermi sea of Eq.~(3) solves Hartree--Fock (the Fock term keeps the band monotonic), with $v^*=2Vs^2/\pi$ and $F/2\pi=2Vs^2/\pi$ so that $M=v^*\left(\begin{smallmatrix}1&-1\\1&-1\end{smallmatrix}\right)$; its trace and determinant vanish, so both eigenvalues are zero while $M\ne0$, i.e.\ $M$ is a single Jordan block with $M^2=0$ (an exceptional point); the finite-$q$ spectrum is real at long wavelength and unstable only near $q=2k_F=\pi$, i.e.\ toward a commensurate charge-density wave (growth rate $0.019t$ at $q=\pi$ for $V=0.1t$). For $V<0$ the Fock term makes the band nonmonotonic, with three Fermi points per side, $D\simeq12|V|C_1/\pi\simeq12|V|/\pi^2$ ($0.111t$ at $V=-0.1t$ in Hartree--Fock; exact diagonalization $0.135t$ at $L=20$, still decreasing).

\emph{Exact diagonalization.} $H=-t_1\sum_i(c_i^\dagger c_{i+1}+{\rm h.c.})-t_3\sum_i(c_i^\dagger c_{i+3}+{\rm h.c.})+V\sum_in_in_{i+1}$ on half-filled rings of $L=10$--$30$ sites, $t_1=3t/8$, closed-shell boundary conditions, translation symmetry; $D_L=L\,\partial^2E_0/\partial\Phi^2$ for total twist $\Phi$ from a symmetric finite difference (steps $0.1$, $0.05$, $0.025$ agree to $2\times10^{-4}$ at $L=24$), Lanczos tolerance $2\times10^{-13}$, full-basis check for $L\le18$. At $t_3=t_1/3$ (Fig.~\ref{s5}, right): $V=0$ gives $D_L\to0$ from below as $L^{-2}$; $D_L/t\in[0.0108,0.0111]$ at $V=0.1t$ and $[0.0205,0.0212]$ at $V=0.2t$ for $L=20$--$30$, i.e.\ $D_L/V=0.108$--$0.111$ and $0.103$--$0.106$; $0.0056t$ at $V=0.05t$ ($L=28$, still rising) and $0.036t$ at $V=0.4t$ ($L\le28$, $D_L/V=0.09$). Whether another $t_3$ restores $D=0$ is not settled: for $V=0.1t$ and $t_3\gtrsim t_1/3$ the smallest value decreases with size ($0.011t$ at $L=20$, $0.009t$ at $26$, $0.0015t$ at $28$, the edge of the sampled window), but already free fermions at $t_3=0.145t$ ($D=0.183t$ exactly, with six Fermi points) give $D_L$ from $0.07t$ to $0.31t$ for $L=20$--$30$, and some interacting rings give $D_L<0$, so much longer chains are needed.

\emph{Luttinger parameter and charge order.} Because the bare velocity vanishes, $V$ sets the only velocity scale and the dimensionless coupling is of order one for every $V$. At half filling umklapp scattering ($4k_F=2\pi$) opens a charge gap once the Luttinger parameter $K_\rho<1/2$. We estimate $K_\rho=L\,S(2\pi/L)$ from the exact ground states, with $S(q)=L^{-1}\sum_{ij}e^{iq(i-j)}\langle n_in_j\rangle_c$; on the XXZ chain the same estimator gives $0.755$ at $L=18$ for $\Delta=1/2$ (exact $K=3/4$) and $0.568$ at $\Delta=1$ (exact $K=1/2$). For the cubic chain $K_\rho$ decreases steadily with $L$ and is below $1/2$ at $V=0.2t$ and $L=20$, while $S(\pi)$ grows (Table~\ref{tK}). In first-order perturbation theory $D_L$ does not change, because $\langle n_in_{i+1}\rangle$ of the Slater determinant does not depend on $\Phi$, so $D_L\propto V$ is nonperturbative. Together with the $q=\pi$ instability of TDHF, these trends suggest that a commensurate charge-density wave with a correlation length beyond the accessible ring sizes gives $D\to0$ for $L\to\infty$; the DMRG calculations below confirm this for $V\geq0.2t$.

\begin{figure*}[t]
\includegraphics[width=0.95\textwidth]{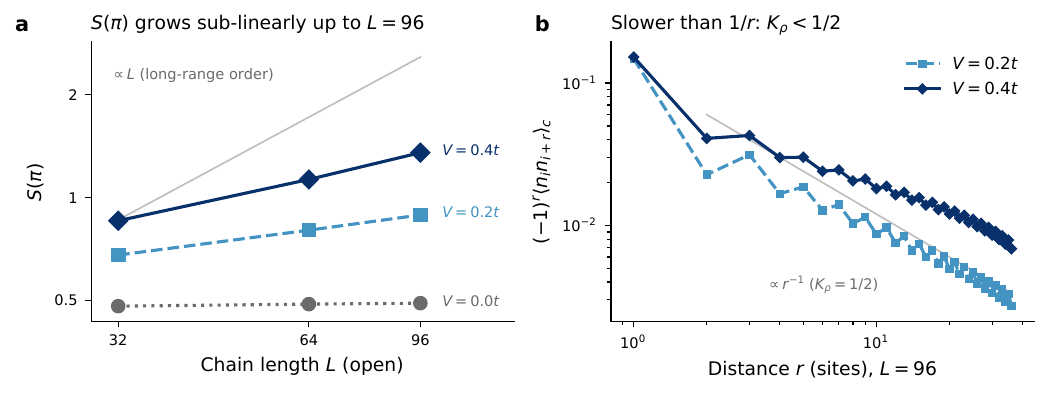}
\caption{DMRG on open half-filled chains. (a)~$S(\pi)$ versus $L$; grey line: slope $1$ (long-range order). (b)~Staggered density correlations at $L=96$ versus distance; grey line: $r^{-1}$, the decay at $K_\rho=1/2$.\label{s7}}
\end{figure*}

\emph{DMRG on open chains.} We use TeNPy~\cite{TeNPy} with particle-number conservation, bond dimension up to $300$ and the mixer, on open half-filled chains of $L=32$, $64$, $96$ sites, $t_1=3t/8$, $t_3=t_1/3$. The structure factor $S(\pi)$, the staggered sum of connected density correlations over the central half of the chain divided by its length, grows with $L$ but more slowly than the $S(\pi)\propto L$ of long-range order (Fig.~\ref{s7}a): $S(\pi)=0.68$, $0.80$, $0.89$ at $V=0.2t$ and $0.86$, $1.13$, $1.35$ at $V=0.4t$, with local exponents $d\ln S/d\ln L=0.24$, $0.25$ and $0.40$, $0.45$, while $S(\pi)\simeq0.49$ at $V=0$. Reading these as $S(\pi)\propto L^{1-2K_\rho}$ gives $K_\rho\approx0.37$ ($V=0.2t$) and $0.28$ ($V=0.4t$). The staggered correlations from site $L/4$ on the $96$-site chain decay as $r^{-2K_\rho}$ with $2K_\rho=0.70$--$0.79$ and $0.55$--$0.56$ for $r\le16$ (Fig.~\ref{s7}b), slower than $1/r$; at larger $r$ the far boundary steepens the decay. These estimates continue the downward drift of the exact-diagonalization values of Table~\ref{tK}. They should be read as qualitative: at the cubic point, long-wavelength estimators on open chains are biased by the boundaries. For $V=0$ the cosine-mode estimator $K=2\pi S_c(k)/k$, $S_c(k)=\sum_{ij}c_ic_j\langle n_in_j\rangle_c$ with $c_i=\sqrt{2/L}\cos[k(i-\tfrac12)]$, $k=\pi/L$, gives $0.46$ even at $L=1024$ instead of $1$, while it gives $1.008$ for the nearest-neighbor chain at $L=128$. Section~\ref{sec:rg} therefore uses infinite-system DMRG.

\begin{figure*}[t]
\includegraphics[width=0.95\textwidth]{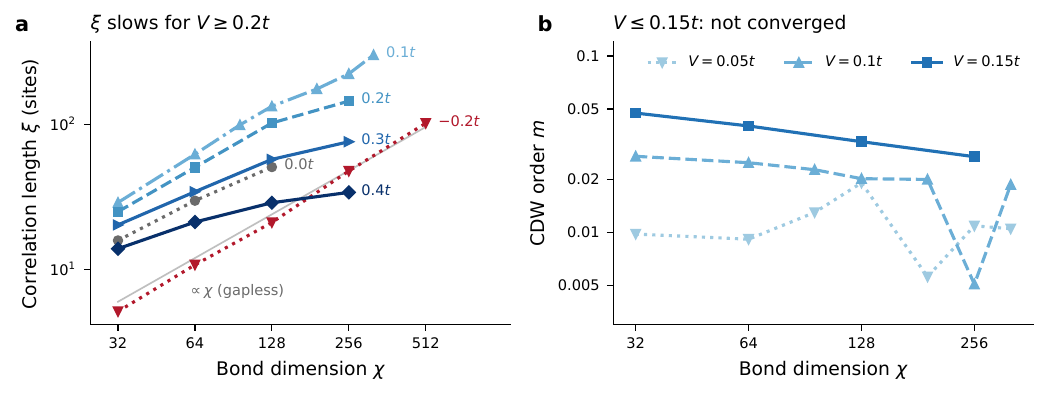}
\caption{Infinite-system DMRG. (a)~Correlation length versus bond dimension; grey line: $\xi\propto\chi$, as for a gapless state. (b)~Staggered density at weak repulsion, not converged up to $\chi=320$.\label{s8}}
\end{figure*}

\emph{Infinite-system DMRG.} With a two-site unit cell~\cite{McCulloch}, started from a charge-density-wave product state, we raise the bond dimension $\chi$ step by step and keep a step only if it lowers the energy per site. The staggered density $m=|n_A-n_B|/2$ converges for $V\geq0.2t$: $m=0.1431$, $0.0916$, $0.0452$ at $V=0.4t$, $0.3t$, $0.2t$ and $\chi=256$, with relative changes $0$, $0.2\%$ and $2.5\%$ from $\chi=128$, and correlation lengths $\xi=34$, $76$, $145$ sites that grow ever more slowly with $\chi$ (Fig.~\ref{s8}a). At $V=0.2t$ a second run with a different bond-dimension schedule gives $m=0.040$ and $\xi=244$ sites at $\chi=256$, so there $m$ is converged only to about $10\%$. For $V=-0.2t$, $m$ falls from $1.6\times10^{-5}$ to $3.4\times10^{-8}$ between $\chi=32$ and $512$ and $\xi$ grows roughly as $\chi$ (from $5$ to $102$ sites), as for a gapless state; at $V=0$, $m\lesssim10^{-3}$ is a bond-dimension artifact. For $V=0.05t$, $0.1t$ and $0.15t$, $m$ decreases or fluctuates between about $0.005$ and $0.05$ up to $\chi=320$ and $\xi$ exceeds $200$ sites (Fig.~\ref{s8}b); steps to $\chi=384$ raised the energy and were discarded. Straight-line fits of $\ln m$ through the three converged points give an rms residual of $0.008$ against $1/\sqrt{V/t}$ (slope $-1.75$) and $0.029$ against $t/V$; with one degree of freedom each, this favors but does not establish the Kosterlitz--Thouless-like form. Extrapolated, it gives $m\approx0.009$ at $V=0.1t$, with correlation lengths beyond our reach.

\begin{table}[b]
\caption{Luttinger-parameter estimate $K_\rho=L\,S(2\pi/L)$ and structure factor $S(\pi)$ from exact ground states of half-filled rings ($t_3=t_1/3$, closed-shell boundary conditions); $D_L$ on the same rings agrees with the values above to $10^{-6}$.\label{tK}}
\begin{ruledtabular}
\begin{tabular}{cccc}
$L$ & $K_\rho$ ($V=0.1t$) & $K_\rho$ ($V=0.2t$) & $S(\pi)$ ($V=0.2t$) \\
\hline
12 & 0.637 & 0.552 & 0.740 \\
14 & 0.604 & 0.531 & 0.762 \\
16 & 0.580 & 0.514 & 0.783 \\
18 & 0.562 & 0.501 & 0.802 \\
20 & 0.548 & 0.491 & 0.821 \\
\end{tabular}
\end{ruledtabular}
\end{table}

\section{Weak repulsion: a single length scale}\label{sec:rg}
\emph{Power counting.} Near the Fermi points $\pm\pi/2$ the band is $\varepsilon\simeq\pm t x^3$, so energies scale as the cube of momenta and the free point has dynamical exponent $z=3$. Under $x\to bx$, $\tau\to b^3\tau$ the fermion field scales as $\psi\sim L^{-1/2}$, and every local four-fermion coupling acquires the factor $L^{z-1}=L^{2}$. A density--density interaction is therefore strongly relevant at the cubic point, with scaling dimension $2$, whereas it is marginal in an ordinary ($z=1$) Luttinger liquid.

\emph{One scale.} The couplings generated by $V\sum_in_in_{i+1}$ near the Fermi points---forward scattering $g_2$, $g_4$, umklapp $g_3$ (allowed at half filling) and the exchange velocity $u=2V/\pi$---are all proportional to $V$. Balancing the curvature energy $t/\ell^3$ against the interaction energy $V/\ell$ gives a single length and a single energy,
\begin{equation}
\ell=\sqrt{t/V},\qquad E_*=t\,(V/t)^{3/2},
\end{equation}
in lattice units. Measured in $\ell$ and $E_*$, the continuum theory of two cubic Fermi points with these couplings contains no parameter: the ratios $u:g_2:g_4:g_3$ are fixed by the lattice interaction and do not depend on $V$. Because the couplings have positive scaling dimension, loop integrals converge in the ultraviolet, and the limit $V\to0$ is controlled by this universal theory. Every dimensionless low-energy quantity---$K_\rho$, $D_L/V$, $\Delta/E_*$, $\xi/\ell$---is therefore a function of $L/\ell$ (or $r/\ell$) alone and approaches a $V$-independent value as $V\to0$. In Hartree--Fock theory the couplings are $u=2V/\pi$, $g_2=V(0)-V(\pi)=4V$ and $g_4=0$, which give a vanishing renormalized velocity and $K=0$, the exceptional point of the TDHF analysis; mean-field theory thus places the universal theory where umklapp is relevant.

\emph{Consequence.} Weak repulsion has no small parameter. If the universal flow of $K_\rho$ goes below $1/2$, umklapp is relevant and every $V>0$ opens a charge gap, with
\begin{equation}
\Delta\propto t\,(V/t)^{3/2},\qquad \xi\propto(t/V)^{1/2},\qquad m\propto(V/t)^{1/2};
\end{equation}
if it stays above $1/2$, no weak repulsion gaps the chain.

\begin{figure*}[t]
\includegraphics[width=0.95\textwidth]{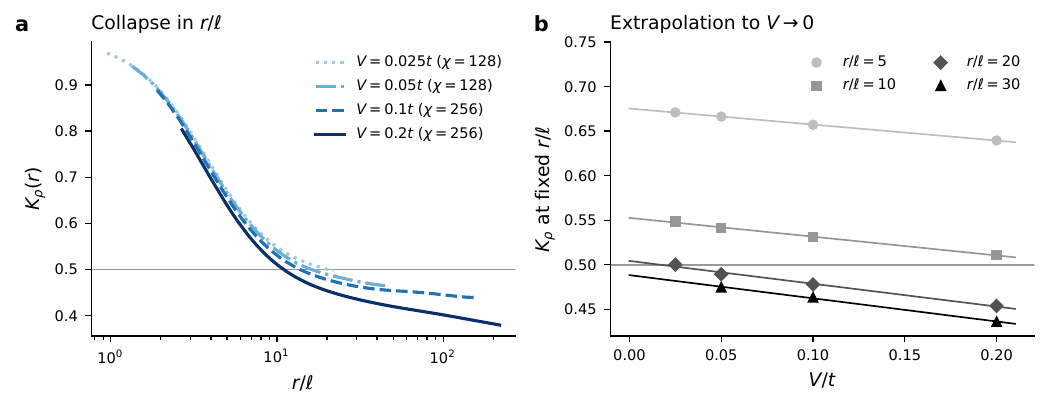}
\caption{Scale-dependent Luttinger parameter from infinite-system DMRG. (a)~$K_\rho(r)$ versus $r/\ell$, $\ell=\sqrt{t/V}$, for four values of $V$ (bond dimensions in the legend); grey line: $K_\rho=1/2$. (b)~$K_\rho$ at fixed $r/\ell$ versus $V$ with linear extrapolation to $V\to0$.\label{s9}}
\end{figure*}

\emph{Test.} The exact-diagonalization data of Table~\ref{tK} already obey the one-scale form: at equal $L/\ell$ the estimates for $V=0.1t$ and $0.2t$ differ by at most $3.5\%$ ($0.571$ vs $0.552$ at $L/\ell=5.4$; $0.549$ vs $0.531$ at $6.3$), compared with $15\%$ at equal $L$, and $D_L/V$ is the same within $5\%$. To reach large $r/\ell$ without boundaries we use infinite-system DMRG (two-site unit cell, bond dimension $\chi\le256$, each step kept only if it lowers the energy) and compute the connected density correlations $C(r)$ out to $r=40\xi$ (at most $6000$ sites), the structure factor $S(q)=C(0)+2\sum_{r\ge1}C(r)\cos qr$, and the scale-dependent Luttinger parameter $K_\rho(r)=2\pi S(q)/q$ at $q=2\pi/r$, used up to $r=2\xi$. The estimator gives $K=1.00$ for the nearest-neighbor chain and for the free cubic chain. For $V=0.025t$, $0.05t$, $0.1t$ and $0.2t$ the curves collapse in $r/\ell$ to within $5$--$7\%$ (Fig.~\ref{s9}a): $K_\rho=0.671$, $0.666$, $0.657$, $0.639$ at $r=5\ell$ and $0.500$, $0.489$, $0.478$, $0.454$ at $r=20\ell$. The residual spread is linear in $V$, as expected for lattice corrections, and extrapolating it gives the universal curve, $K_\rho=0.675$, $0.553$, $0.504$, $0.488$ at $r/\ell=5$, $10$, $20$, $30$ (Fig.~\ref{s9}b). It crosses $1/2$ at $r\approx20\ell$ and keeps decreasing (at $V=0.05t$ from $0.489$ at $20\ell$ to $0.467$ at $40\ell$), as expected for a flow into the gapped regime rather than toward a Luttinger liquid with $K_\rho>1/2$. The gap therefore opens for every repulsion, but only on lengths of tens of $\ell$; this is why the order parameter at $V\le0.15t$ does not converge at the accessible bond dimensions (Fig.~\ref{s8}b).

\section{Numerical methods}
\emph{Quadratures.} $D(T)/T^{2/3}=1.09676$ at $T=10^{-6}t$, within $10^{-4}$ of the analytic coefficient ($0.17\%$ finite-temperature difference at $T=10^{-4}t$); the bath integral is unchanged on refining the momentum grid; the attractive Hartree--Fock weight changes by $3\times10^{-5}$ on fourfold refinement. \emph{Disorder.} Lyapunov exponents use up to $4\times10^7$ sites (lengths $1.6\times10^7$ and $6.4\times10^7$ differ by $0.1\%$); the density of states uses $8\times10^6$ sites and an energy bin $0.2E_w$ (length changes it by $0.2\%$, halving the bin by $0.25\%$); $D_0$ at $w=0.05$ changes by $1.3\%$ between $1600$ and $3200$ sites, but it still rises by $1.2$--$1.7\%$ per doubling from $400$ to $3200$ sites, beyond the statistical error, so the $D_0$ values carry a systematic uncertainty of a few percent; pulse currents on $800$ and $1600$ sites differ by less than $1\%$ of the clean current. \emph{Code.} The Python, C and C++ programs and the data generating all figures and numbers are openly available at Zenodo, \href{https://doi.org/10.5281/zenodo.25394090}{doi:10.5281/zenodo.25394090}.